\documentclass[
 aps, pra,
 amsmath,amssymb,
 12pt,
 final,
tightenlines,
 nofootinbib,
 superscriptaddress,
 ]
{revtex4}

\usepackage[utf8x]{inputenc}
\usepackage[english]{babel}
\usepackage{graphicx,times}
\usepackage{natbib}

\def\squareforqed{\hbox{\rlap{$\sqcap$}$\sqcup$}}

\def\sq{\ifmmode\squareforqed\else{\unskip\nobreak\hfil
\penalty50\hskip1em\null\nobreak\hfil\squareforqed
\parfillskip=0pt\finalhyphendemerits=0\endgraf}\fi}

\def\arcsec{\hbox{$^{\prime\prime}$}}

\def\utw{\smash{\rlap{\lower5pt\hbox{$\sim$}}}}

\def\udtw{\smash{\rlap{\lower6pt\hbox{$\approx$}}}}

\def\diameter{{\ifmmode\mathchoice
{\ooalign{\hfil\hbox{$\displaystyle/$}\hfil\crcr
{\hbox{$\displaystyle\mathchar"20D$}}}}
{\ooalign{\hfil\hbox{$\textstyle/$}\hfil\crcr
{\hbox{$\textstyle\mathchar"20D$}}}}
{\ooalign{\hfil\hbox{$\scriptstyle/$}\hfil\crcr
{\hbox{$\scriptstyle\mathchar"20D$}}}}
{\ooalign{\hfil\hbox{$\scriptscriptstyle/$}\hfil\crcr
{\hbox{$\scriptscriptstyle\mathchar"20D$}}}}
\else{\ooalign{\hfil/\hfil\crcr\mathhexbox20D}}%
\fi}}

\newcommand{\ab}{Astrophysical Bulletin }

\newcommand{\aap}{Astron. and Astrophys. }

\newcommand{\aaps}{Astron. and Astrophys. Suppl. }

\newcommand{\aj}{Astron.~J. }
\renewcommand{\apj}{Astrophys.~J. }

\newcommand{\araa}{Annual Rev. Astron. Astrophys. }

\newcommand{\bsao}{Bull. Spec. Astrophys. Obs. }

\newcommand{\mnras}{Monthly Notices Royal Astron. Soc. }

\newcommand{\pasp}{Publ. Astron. Soc. Pacific }
\newcommand{\arep}{Astronomy Reports }

\input{maik.rty}

\begin{document}

\title{Instability of the optical spectrum of the yellow hypergiant V1302 Aql (=IRC+10420)
        near the Yellow Void}

\author{A.S.~Miroshnichenko}
\affiliation{University of North Carolina at Greensboro, PO Box 26170, Greensboro, NC 27402-6170, USA}
\affiliation{Fesenkov Astrophysical Institute, Observatory 23, 050023, Almaty, Kazakhstan}
\author{V.G.~Klochkova}
\affiliation{Special Astrophysical Observatory, Nizhnii Arkhyz, 369167 Russia}
\email{Valentina.R11@yandex.ru}
\author{G.S.~Zhuklevich}
\author{V.E.~Panchuk}
\affiliation{Special Astrophysical Observatory, Nizhnii Arkhyz, 369167 Russia}

\begin{abstract}
We present the results of a study of the optical spectrum of the hypergiant V1302\,Aql, the optical counterpart of the infrared source IRC+10420, based on high-resolution spectroscopic data ($R \ge 60,000$) obtained at the 6\,m BTA telescope with the NES spectrograph in 2018--2026. Systematic variations in the intensity of the double-peaked H$\alpha$ emission formed in the region of a fast aspherical wind were recorded. A decrease of the intensity of the blue wing peak was observed for the first time, alongside a significant drop and subsequent rapid ($\sim$100 days) growth of the intensity of the red wing peak of the profile.
The set of spectra from 2018--2026 confirmed the constancy of the forbidden line emission positions Vr(Emis-forb) = $65.0 \pm 0.3$ km\,s$^{-1}$, matching the BTA\,+\,NES observations from 2001--2014, providing a precise systemic velocity of Vr$_{\rm sys}$ = $65.0 \pm 0.3$ km\,s$^{-1}$. While the intensity and positions of forbidden emission lines remained invariant, the variability of permitted emission lines was revealed, testifying to the instability of the gaseous envelope.
We found variations of photospheric-type absorptions velocities with a mean value of V$_{\rm mean} = 75.0 \pm 0.4$ km\,s$^{-1}$ and a standard deviation of K = 1.02 km\,s$^{-1}$, which is close to earlier estimates from 2001--2014 and may indicate the presence of pulsations with a small amplitude during the first quarter of the 21st century.
However, the value of Vr$_{\rm mean} = 63.7 \pm 0.3$ km\,s$^{-1}$ for 2001--2014 is lower than that derived for 2018--2026 by 11.3 km\,s$^{-1}$ and closer to the systemic velocity.
Spectra from two dates in 2025 exhibit a permitted emission velocity difference of 20 km\,s$^{-1}$, which, combined with the distinct behavior of the H$\alpha$ profile in the same year, points to a disruption in stability of the complex envelope and suggests upcoming significant changes in the V1302\,Aql system.
\end{abstract}
\maketitle

\section{Introduction}
The star V1302\,Aql in the system of the bright infrared source IRC+10420 is a recognized member of a small family of yellow hypergiants (YHG) that possess an extremely high luminosity and specific spectral features \citep{Jager}. High angular resolution imaging by the Hubble Space Telescope (HST) demonstrated the presence of an extensive and inhomogeneous circumstellar environment with a characteristic scale of $\sim 5\arcsec$ \citep{Hump1997}. This discovery triggered investigations of the object using various observational techniques. The evolutionary predecessors of YHG are massive stars with initial masses M$_{\rm init} \ge 20$ M$_{\odot}$.

Having lost a significant fraction of their mass after leaving the Main Sequence, these stars become red supergiants and subsequently transition into the YHG stage. According to the review  \citep{Kraus2024}, a typical luminosity of a YHG is $\log$ L/L$_{\odot} \sim 5.4-5.8$. On the Hertzsprung–Russell diagram (HRD), these objects reside near the Eddington limit across a broad range of effective temperatures (T$_{\rm eff}$) from 4,000 to 6,000 K outside of eruptive states. During evolutionary phases accompanied by mass loss rates ranging from $10^{-4}$ to $10^{-3}$ M$_{\odot}$\,yr$^{-1}$ \citep{Genderen}, they produce a circumstellar environment that encompasses a pseudophotosphere, a region of intense neutral hydrogen emission, an optically thick structured disk, and a dust envelope.

The observational history of V1302\,Aql is filled with manifestations of major transformations in its optical spectrum. For a long time, it was considered a low-mass post-AGB supergiant with a large infrared excess \citep{Hrivnak}.  Authors \citep{Jones93} conducted a comprehensive investigation of V1302\,Aql, noted key optical spectral features, and proposed an alternative evolutionary scenario involving a star with M$_{\rm init}$ $\sim 40$ M$_{\odot}$ that experienced a heavy mass loss during previous evolutionary stages. However, these authors ultimately classified it as a protoplanetary nebula while emphasizing its exceptionally high luminosity (using the intensity of the O\,{\sc i}\,7774 \AA\, triplet as a diagnostic criterion).

A strong H$\alpha$ emission and the forbidden doublet [Ca {\sc ii}]\,7291 \& 7324\,\AA\, were discovered in the spectrum of this F--type supergiant  in the article \cite{Irvine}, initiated long-term spectroscopic monitoring at several telescopes, including the 6\,m Big Telescope Alt-azimuthal (BTA) of the Special Astrophysical Observatory in Northern  Caucasus, Russia. As a result, refined determinations of important parameters, such as spectral features, luminosity, and atmospheric chemical abundances \citep{Jones93,Oudm94, Oudm96, Klochkova97}, put V1302\,Aql among the most massive evolved stars at the YHG phase.

By modeling the spectral energy distribution in a wide wavelength range, Oudmaijer et al \citep{Oudm96} confirmed a high luminosity of V1302\,Aql and concluded that it has evolved past the red supergiant stage. This result was recently corroborated by Oudmaijer et al \citep{Oudm2022} based on the Gaia DR3 distance \citep{Gaia}.

The family of YHGs in our Galaxy is small and exhibits a wide diversity of observed properties \citep{YHG, Genderen, Kraus2024}. The properties of YHGs discussed here were compiled also  in the
review  \citep{YHG}. They include the absolute magnitude M$_V$, the pulsation amplitude, the shell expansion velocity V$_{\rm exp}$, the microturbulent velocity, the presence of emission lines and variability of the profiles of H$\alpha$, forbidden [Fe {\sc ii}] and other metallic lines, the presence of [Ca\,{\sc ii}]~7291 \&
7324\,\AA\, doublet emission and high-excitation forbidden emissions of  [N\,{\sc ii}].

The rarity of YHGs is naturally explained by short duration of this evolutionary phase and the accompanying high mass-loss rates. It is worth mentioning here V509\,Cas (IRAS\,22579+5640), a close relative of V1302\,Aql within the YHG class that we will discuss below.  Similarly to V1302\,Aql, this star has traversed a long trajectory on the HRD and approached the low-temperature boundary of a narrow, isolated region of the HRD termed the Yellow Void by authors \citep{Nieuwen2012}.

In recent decades, intense astrophysical interest has been directed toward V1302\,Aql due to its location in the Yellow Void since the study in  the paper \citep{JagerN}. For over more than 30 years, starting in 1992, optical spectroscopic observations of V\,1302 Aql have been conducted at the 6\,m BTA telescope. Key results from this long-term program include the  creation of an atlas of the optical spectrum \citep{atlas}; classification of the star as an A5\,{\sc i}a supergiant; determination of the fundamental parameters (T$_{\rm eff} = 8,500$ K, $\log$ g = 1.0, a high turbulent velocity of
12~km\,s$^{-1}$, a solar metallicity and nitrogen enrichment \citep{Klochkova97}; and the conclusion that the growth of   T$_{\rm eff}$ stopped near the turn of the century alongside a stable kinematic state of the pseudophotosphere \citep{Klochkova2016}.

Analyzing the observed track of V1302\,Aql on HRD from the Eddington limit toward the Yellow Void, some authors \citep{Oudm98, Hump2002, Gordon} emphasized that this transition is driven by changes in the optically-thick wind parameters rather than rapid structural changes in the stellar interior. Upon entering the Yellow Void, the object remained quite stable for $\sim$40 years, as was confirmed by multi-decade photometric data  (e.g. ASAS databases~\citep{Kochanek}) and long-term optical spectroscopy \citep{Klochkova2016}.

However, the very duration of its residence in the sparsely populated Yellow Void region suggests a possibility of a close departure and consequently major physical transformations. In the early 2000's, forecasts emerged that V1320\,Aql might soon shed its opaque wind and pseudophotosphere, leaving the Yellow Void to evolve into a hotter star \citep{Hump2002, Oudm2013}. The expectation of significant changes necessitates continued high-resolution spectroscopic monitoring. In this paper, we present new high-resolution spectroscopic results for V1302\,Aql from 2018--2026 in comparison to similar previous observations. Sect.\,\ref{observ} describes  briefly observations and data reduction,  Sect.\,\ref{results} summarizes the main results and compares them with published data, and Sect.\,\ref{conclus} presents our conclusions.

\section{Observations and data reduction}\label{observ}

New spectroscopic data for V1302\,Aql were obtained using the echelle spectrograph NES
\citep{NES} at the Nasmyth focus of the 6\,m BTA telescope. The observational dates are listed
in Table\,\ref{tab1}.
The stationary mounting of the spectrograph ensures high technical stability. The spectral resolving power is $R = \lambda/\Delta \lambda \ge 60 000$, and the signal-to-noise ratio along \'echelle orders varies by a factor of $\sim$1.5.
Additionally, the signal decreases noticeably toward the short-wavelength end of echelle frames due to a high interstellar reddening. The NES spectrograph is equipped with a large-format $4608\times2048$ CCD array (pixel size $13.5\times13.5 \mu$m, readout noise 1.8\,e$^{-}$). The recorded spectral range spans $\Delta \lambda = 470-778$ nm.

 In order to reduce light losses without compromising the spectral resolution, NES is equipped with an image slicer that divides the stellar image into three slices. However, our observations taken in 2025--2026 were conducted without the image slicer. The half-width of the lines in the ThAr comparison spectra is typically 0.15\,\AA{} or 4-5\,km\,s$^{-1}$, whereas that of the details in the object's spectrum is much wider. As our experience shows, using the image slicer allows us to record spectra of stars $\sim$1 magnitude fainter without a loss of spectral resolution \citep{NES}.

 The extraction of 1D spectra from 2D echelle frames was performed using the {\it ECHELLE} context of the {\it MIDAS} package, modified  in \citep{MIDAS} to accommodate the \'echelle geometry of NES. Cosmic ray hits were removed by median averaging sequential pairs of spectra. The wavelength
calibration was established using a Th-Ar hollow cathode lamp. All subsequent processing steps were performed using the updated {\it DECH20t} package \citep{DECH}. The velocity measurements were carried out line-by-line for various spectral feature categories. The measurement uncertainty for the velocities using telluric features and interstellar lines (Na\,{\sc i} \& K\,{\sc i} doublets) does not exceed 0.25 km\,s$^{-1}$ per line, while for broad stellar features the uncertainties do not exceed 1.0~km\,s$^{-1}$.

 We note that we use only heliocentric radial velocities in Table\,\ref{tab1}, all Figures, and throughout the text. We always refer to them as just velocities.

\begin{table*}[ht!]
\medskip
\caption{Velocities and standard deviations for selected line types in the spectra of V1302\,Aql
(2018--2026) compared with earlier BTA data. The numbers of measured lines are given in parentheses.}
\begin{tabular}{lllllll}
\hline
    & \multicolumn{6}{c}{V$_{\odot}$, km/s }  \\ 
 \cline{2-7}
    Dates & Emis-forb   & Pure-abs        & P\,Cyg-emis    &  P\,Cyg-abs      & Emis-perm & DIBs \\
\hline
\hspace{0.5cm} 1 &\hspace{1cm} 2&\hspace{1cm}  3 &\hspace{1cm} 4 &\hspace{1cm} 5 &\hspace{1cm} 6 &\hspace{0.5cm} 7\\[-5pt]
\hline
16.05.1997$^{1}$& 65\,(8)      & 70\,(6)           & 40\,(7)          & 90\,(10)         &54\,(12)          & 2\,(15) \\[-8pt]
2001$\div$2014$^2$ &65.2$\pm0.3$&$63.7\pm0.3$      &$40.5\pm0.5$      &$80.7\pm0.4$      &$62.0\pm0.4$      &$4.6\pm 0.2$ \\
\cline{1-7}
10.04.2018 &$67.6\pm0.9$\,(6)  &$74.6\pm1.1$\,(14) &$43.6\pm0.5$\,(4) &$64.3\pm1.9$\,(16)&$71.2\pm1.8$\,(24)&$3.2\pm0.8$\,(16)\\[-5pt]  
29.11.2020 &$65.9\pm0.3$\,(8)  &$70.8\pm1.3$\,(11) &$42.3\pm0.9$\,(19)&$52.0\pm1.5$\,(23)&$84.9\pm3.8$\,(7) &$2.7\pm0.9$\,(13)\\[-5pt]  
17.06.2025 &$64.8\pm0.1$\,(4)  &$77.8\pm1.2$\,(7)  &$44.0\pm0.2$\,(20)&$60.6\pm1.4$\,(25)&$85.3\pm3.3$\,(9) &$2.4\pm1.0$\,(13)\\[-5pt] 
01.10.2025 &$64.6\pm0.7$\,(6)  &$74.4\pm2.5$\,(6)  &$43.8\pm0.9$\,(16)&$89.7\pm1.8$\,(15)&$64.3\pm1.4$\,(22)&$3.3\pm0.4$\,(24)\\[-5pt] 
23.06.2026 &$66.1\pm0.5$\,(14) &$77.3\pm0.9$\,(8)  &$37.7\pm0.2$\,(37)&$85.0\pm0.2$\,(30)&$65.6\pm0.3$\,(32)&$2.8\pm0.2$\,(17)\\[-5pt] 
02.07.2026 &$64.7\pm0.2$\,(11) &$75.0\pm0.6$\,(7)  &$39.8\pm0.1$\,(31)&$88.2\pm0.1$\,(36)&$64.3\pm0.2$\,(30)&$2.8\pm0.1$\,(16)  \\     
\cline{1-7}
2018$\div$2026$^{3}$&$65.6\pm0.2$&$75.0\pm0.4$     &$41.9\pm0.5$      & $72.6\pm2.6$     & $72.8\pm1.8      $&$2.9\pm0.1$ \\
\hline
\multicolumn{6}{l}{\footnotesize{$^1$ --  data taken   with the intermediate-resolution
  spectrograph PFES \citep{PFES}; }} \\ [-10pt]
\multicolumn{6}{l}{\footnotesize{$^2$ --  mean velocity from the NES data for 14 nights in       2001$\div$2014  \citep{Klochkova2016},}} \\  [-10pt]
\multicolumn{6}{l}{\footnotesize{$^3$ -- mean velocity for 6 nights in 2018$\div$2026.}} \\
\end{tabular}
\label{tab1}
\end{table*}

\section{Main results}\label{results}

\begin{figure}[hbtp]
\vbox
{\includegraphics[angle=0,width=0.6\textwidth,bb=0 0 710 520,clip]{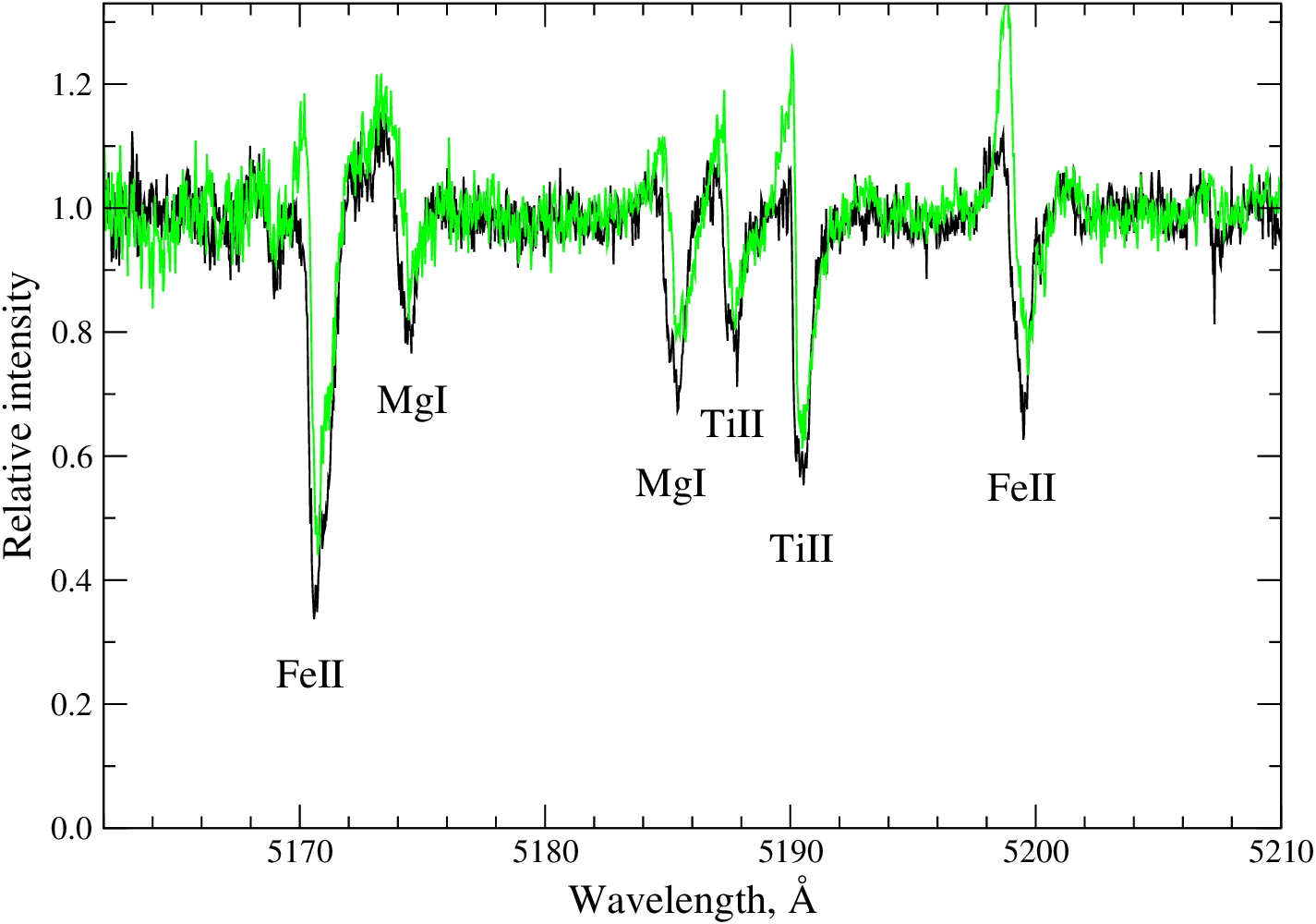}
\vspace{-0.5cm}
\includegraphics[angle=0,width=0.6\textwidth,bb=0 0 710 520,clip]{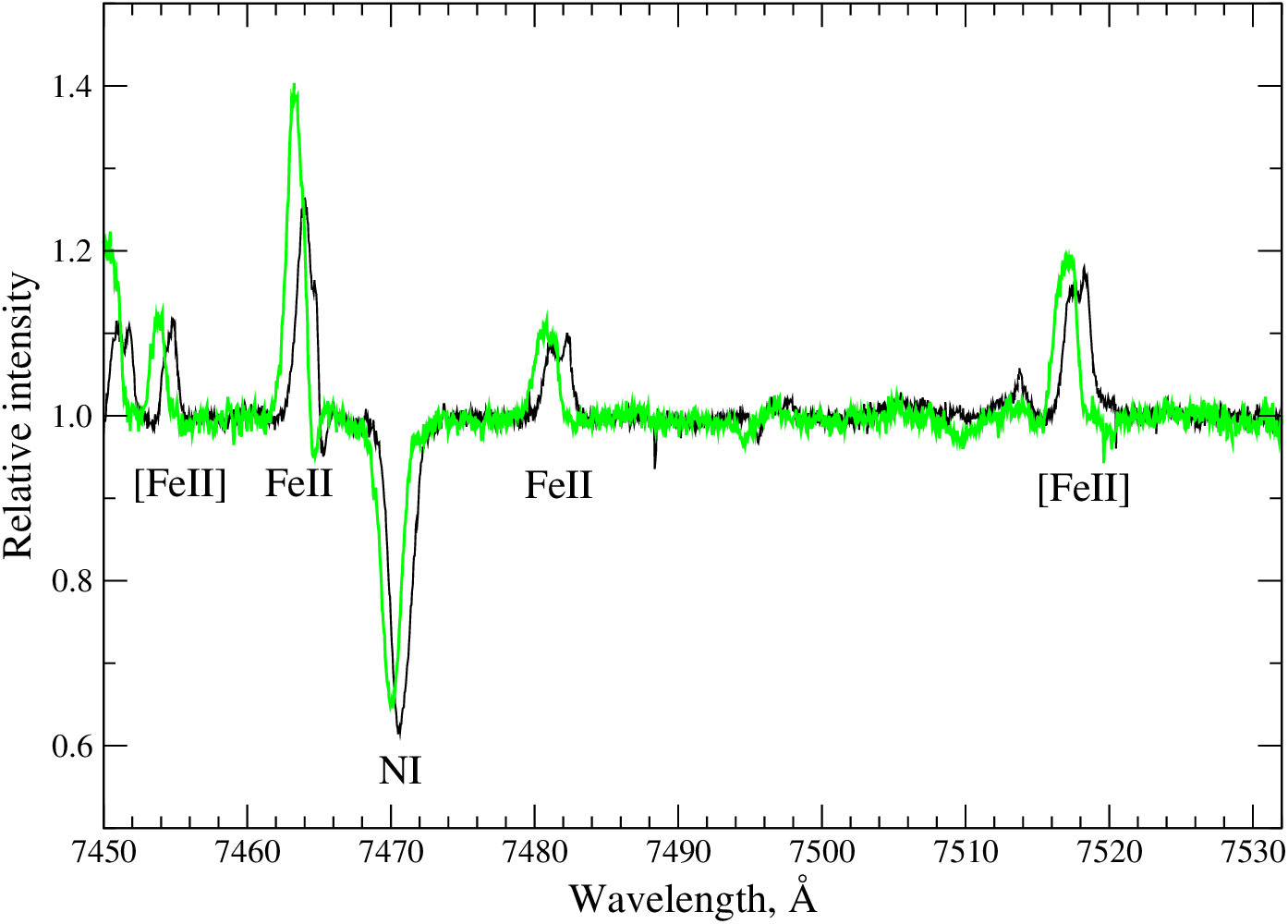}}
\caption{Two fragments of the spectra of V1302\,Aql:  29.11.2020 -- black line, 01.10.2025 --  green.
   Main details are identified}
\label{fig1}
\end{figure}

The diverse spectral features of V1302\,Aql in the optical range have been well documented since studies \citep{Oudm96, Klochkova97}, and the publication of the spectral atlas, which compared V1302\,Aql to the B[e] supergiant MWC\,314 \citep{atlas}. The optical spectrum of V1302\,Aql is characterized by a broad double-peaked H$\alpha$ emission reflecting the presence of a circumstellar gaseous disk; photospheric-type absorption lines (e.g., N\,{\sc i}, He\,{\sc i}, and Si\,{\sc ii}) originating in an expanding pseudophotosphere with a strong macroturbulence; numerous permitted metallic emissions with P\,Cygni type profiles (dominated by Fe\,{\sc ii}, Ti{\,\sc ii}, Cr\,{\sc ii}, and Sc\,{\sc ii}) as well as metallic emission features that exhibit inverse P~Cygni type profiles, whose presence is well illustrated in both panels of Fig.\,\ref{fig1}.

The set of low-excitation forbidden emissions formed in the circumstellar disk is small in the spectrum of V1302\,Aql. As shown in  \citep{atlas}, the most prominent forbidden lines include the [Ca\,{\sc ii}] (1F) 7291 \& 7324 \AA\, doublet, [O\,{\sc i}] 6300 \& 6364 \AA, and [Fe {\sc ii}] 7155, 7452~\AA{},
all of which maintain constant positions over time that strictly correspond to the systemic velocity \citep{atlas, Klochkova2016}.

The presence of the H$\alpha$ emission and forbidden disk emissions indicates a similarity between the physical state of the circumstellar structure of V1302\,Aql and that of highly luminous stars exhibiting the B[e] phenomenon  \citep{Mir2023, CICam, Naurz}.
The luminosities of B[e] supergiants span a range $\log$ (L/L$_{\odot}) = 4-6$ \citep{Kraus2019}. Both YHGs and B[e] supergiants feature central stars that have undergone intense mass loss creating structured circumstellar environments.
The similar luminosity range, common type of internal structure of the systems, and the main spectral characteristics of YHGs and B[e] supergiant systems suggest a possible evolutionary connection between them. The validity of this assumption is well illustrated by the location of well-studied YHGs and B[e] supergiants in Fig.\,1  in the article \citep{Aret2017}, whose authors concluded that YHGs may appear as B[e] supergiants after reaching the blue boundary of the Yellow Void.

The objects closest to V1302\,Aql in the optical spectral characteristics are well-studied stars with the B[e] phenomenon, MWC\,17 \citep{MWC17} and 3\,Pup \citep{3Pup}.
Based on long-term studies of 3\,Pup, authors \citep{3Pup_Mir} concluded that it represents a sufficiently massive star in a binary system of the FS\,CMa-type with a low-mass hot stripped companion and exhibits a variable double-peaked H$\alpha$ line profile.

\subsection{Behavior of the Complex H$\alpha$ Profile}

Since the early 1990's, powerful double-peaked H$\alpha$ emission has been dominating the optical spectrum of V1302\,Aql \citep{Oudm94, Klochkova97}. Intriguingly, two decades earlier, Humphreys et
al. \citep{Hump1973}, noting the similarity of the absorption spectrum of V1302\,Aql to that of
$\eta$~Car prior to its 1895 outburst, as well as the significant equivalent width of the O {\sc i} 7774 \AA\, triplet, suggesting a high luminosity of V1302\,Aql, did not report the presence of H {\sc i} emissions in its spectrum. This fact may indicate a recent and sufficiently rapid formation of a circumstellar hydrogen structure in the V1302\,Aql system.

\begin{figure}[hbtp]
\hbox{\includegraphics[angle=0,width=0.65\textwidth,bb=0 0 700 790,clip]{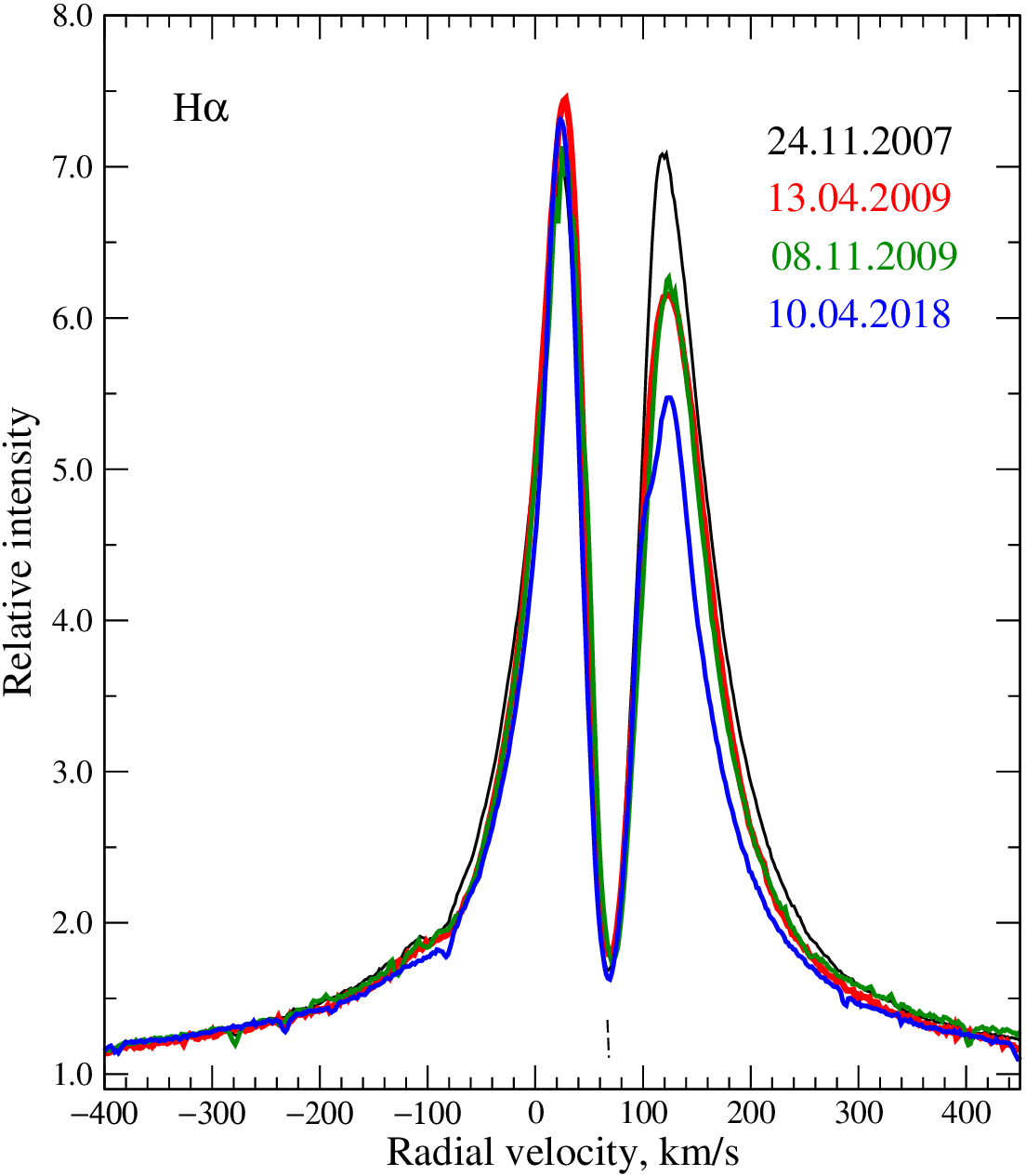}
\hspace{-2.8cm}
\includegraphics[angle=0,width=0.65\textwidth,bb=0 2 700 790,clip]{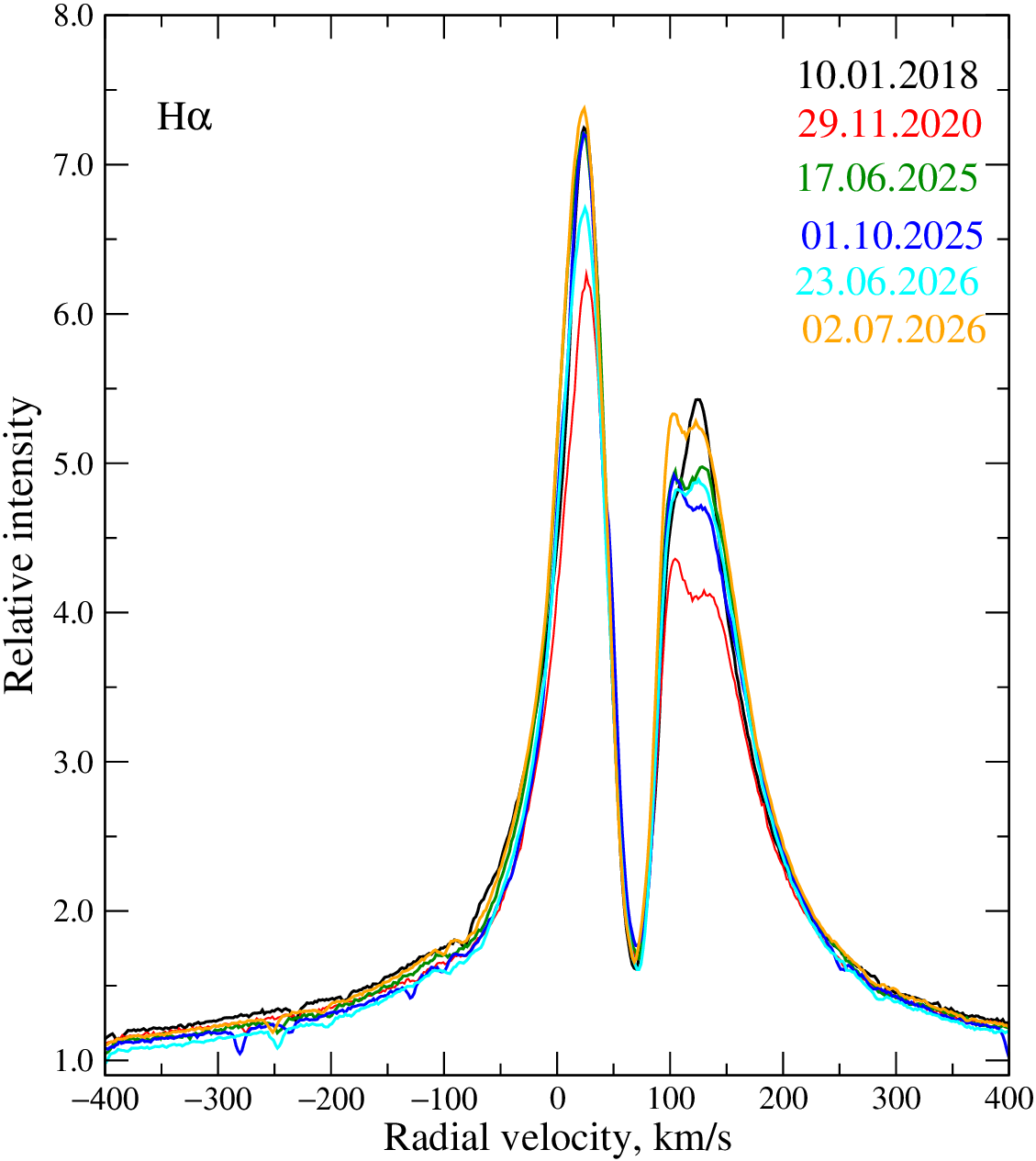}}
\caption{Temporal variations of the H$\alpha$ profile. The profiles taken on different nights listed in the panels are shown by different colors. Left panel: 24.11.2007 -- black; 13.04.2009 -- red; 08.11.2009 -- dark green; and 10.04.2018 -- blue. Right panel: 10.04.2018 -- black (shown for comparison); 29.11.2020 -- red; 17.06.2025 - dark green; 01.10.2025 -- blue; 23.06.2026 -- cyan; and 02.07.2026 -- orange. The short dashed vertical line here and in the following Figures shows the systemic velocity V$_{\rm sys} = 65.0$ km\,s$^{-1}$.}
\label{fig2}
\end{figure}

Comparing the H$\alpha$ profiles and features of other types over the course of the long-term spectral monitoring of V1302\,Aql with the BTA + NES, we noted changes in the profile behavior. To illustrate such changes in the behavior of features of different types over time, Figs.\,\ref{fig2}-- \ref{fig4} show the profiles of the double-peaked H$\alpha$ emission and those of other types of spectral features listed above that were recorded in the spectra of V1302\,Aql during the most recent years. The entire set of characteristic features reproduces the properties found in the spectra obtained in previous decades \citep{atlas, Klochkova2016}.

In the left panel of Fig.\,\ref{fig2}, the different behavior of the profile wings over time is noteworthy: while their positions remain unchanged and the intensity of the short-wavelength wing changes only slightly during 2007–2018, the intensity of the long-wavelength wing decreased by 30\%. The difference in the behavior of the H$\alpha$ wings is consistent with the geometry of a hydrogen envelope in the form of an hourglass with a small opening angle, proposed by the authors of \citep{Oudm2013} and confirmed by observations  Koumpia et al.~\citep{Koumpia22}.

The agreement between the profiles obtained in April and November 2009 indicates that the characteristic timescale of profile variability is longer than six months. At the same time, over the one-and-a-half-year interval from November 2007 to April 2009, a significant decrease in the intensity of the red wing can be clearly seen in the left panel of Fig.\,\ref{fig2}.

The right panel of Fig.\,\ref{fig2} shows the H$\alpha$ profiles obtained during the last five years of our observations. The spectrum taken in 2018 is shown again for comparison, allowing us to conclude that the H$\alpha$ profile changed significantly between April 2018 and November 2020.
Here, unlike the profiles in the left panel, a change in the behavior of both wings is clearly visible: a significant decrease in the intensity of both peaks from 2018 to 2020, followed by their rapid increase over a 100--day interval in 2025.
The intensity of the long-wavelength peak of this line during these years did not reach the value recorded in 2018 and, in general, decreased by 30\%, reaching the minimum value recorded throughout all the years of our observations. Throughout the entire period of our observations, the intensity of the long-wavelength wing exceeded that of the short-wavelength wing only in the spectrum obtained on 24.11.2007. This event did not occur again until now.

In addition, a fine structure appeared at the top of the long-wavelength wing in 2020, which persisted in the spectra obtained in 2025–-2026 during the rapid increase in the intensity of this wing, which occurred in only 100 days. The presence of this fine structure reflects the inhomogeneity of the envelope structure, which is clearly manifested in the image of the object obtained with the HST.

Thus, we conclude that substantial changes in the intensity of both H$\alpha$ peaks were recorded while their positions remained constant. The results of recent changes in the H$\alpha$ line allow us to conclude that changes in its intensity have become more frequent.
Comparison of the H$\alpha$ profiles in Fig.\,\ref{fig2} also leads to the conclusion that the widths of both wings have changed substantially over time.
Although the intensity of the long-wavelength peak decreases systematically, its width remains nearly the same (see left panel of Fig.\,\ref{fig2}).

At the same time, the restoration of the line wings intensity and width in October 2025 to the levels observed in 2018 is particularly notable, as clearly illustrated in the right panel of    Fig.\,\ref{fig2}.
Thus, in the case of V1302\,Aql, the formation of the H$\alpha$ profile is dominated by the envelope with an inhomogeneous density distribution. The possible influence of a variable accretion cannot be excluded either, as indicated by the nverse P~Cyg type profiles of the Fe {\sc ii} 6456 \AA\, line (see Fig.\,\ref{fig3}).

\subsection{Forbidden and Permitted Metallic Emission Lines}

Parts of the spectra of V1302\,Aql shown in Fig.\,\ref{fig1} demonstrate a representative set of its spectral features. In the upper segment, which covers the period from 2020 to 2025, emissions associated with inverse P~Cygni profiles intensified, particularly in the lines of Ti\,{\sc ii} and Fe\,{\sc ii} ions, and to a lesser extent in the Mg\,{\sc i} lines (see top panel of Fig.\,\ref{fig1}). A comparison of this segment with the corresponding segment of the 2013 spectrum (Fig.\,1 in \citep{Klochkova2016})  reveals a significant increase in the depths of the Mg\,{\sc i} absorption components over time. Judging by the data in Fig.\,1  \citep{Klochkova2016}, such an increase did not occur during the previous decade.

\begin{figure}[hbtp]
\hbox{
\includegraphics[angle=0,width=0.35\textwidth,bb=0 0 650 710,clip]{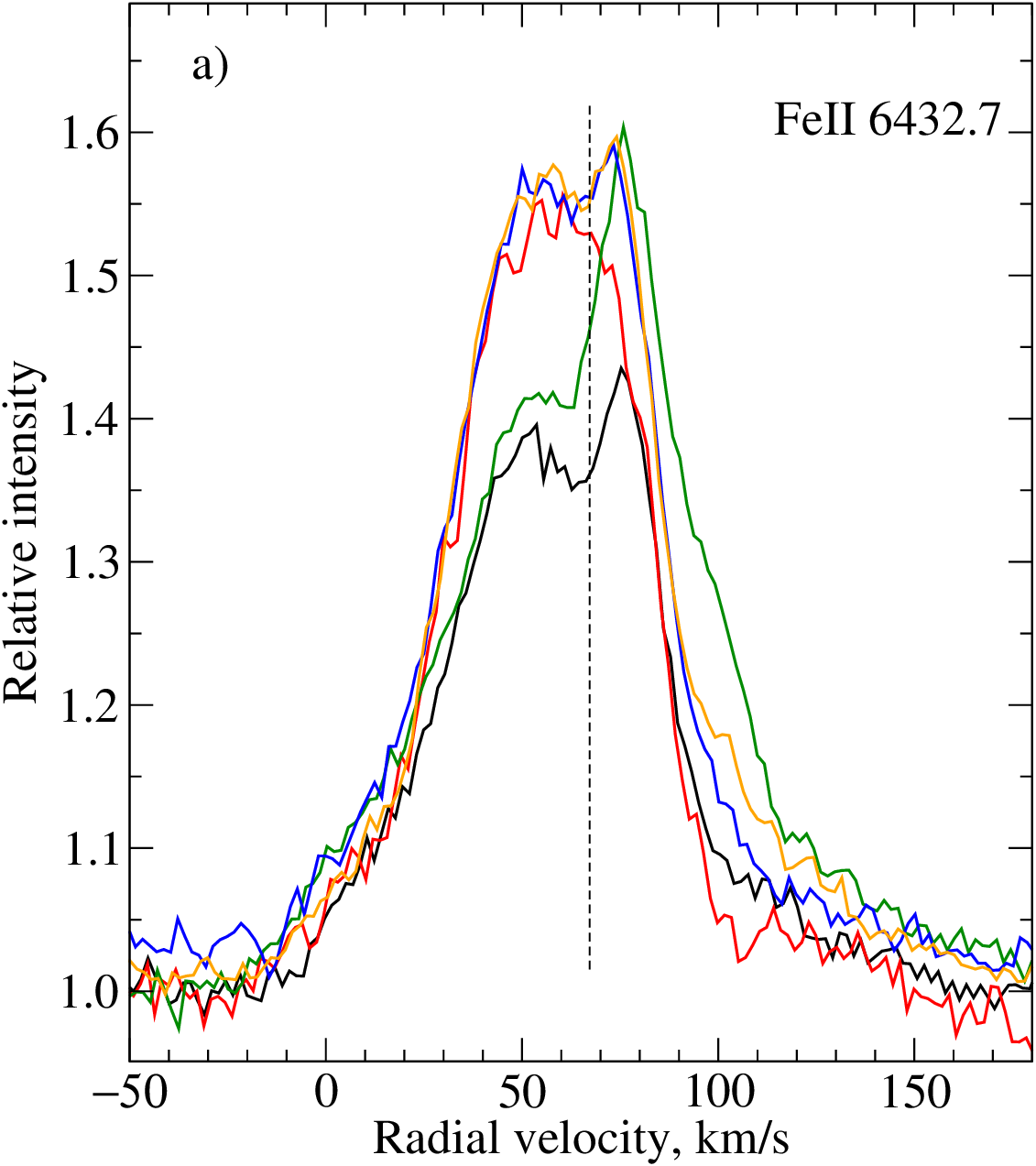}
\hspace{-1.0cm}
\includegraphics[angle=0,width=0.35\textwidth,bb=0 0 650 720,clip]{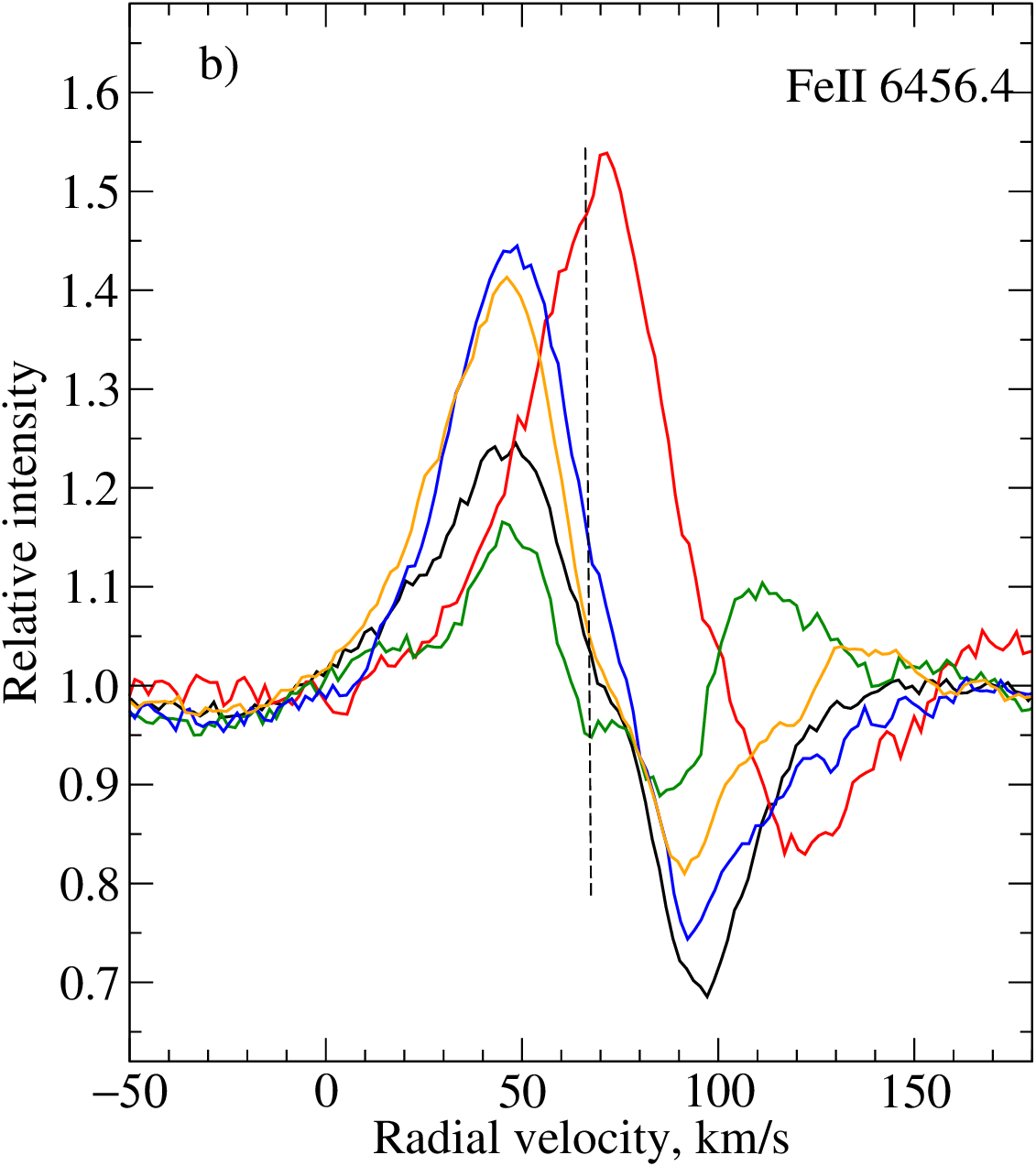}
\hspace{-1.0cm}
\includegraphics[angle=0,width=0.35\textwidth,bb=0 0 650 720,clip]{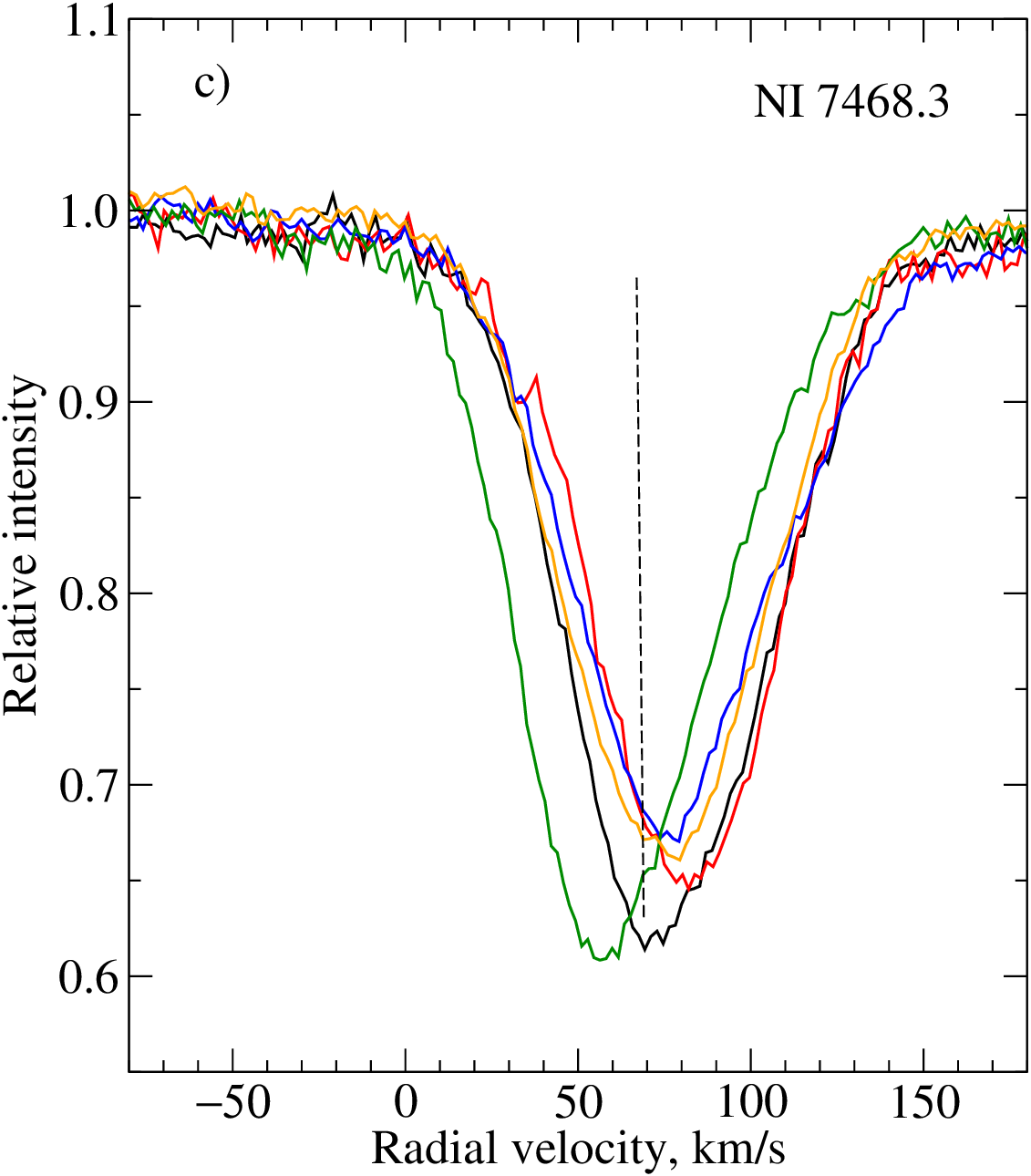}}
\caption{Profiles of selected permitted  lines taken on different years shown by the following colors: 2018 -- dark green; 2020 - black; 17.06.2025 -- red; 01.10.2025 -- blue; and 02.07.2026 -- orange.  }
\label{fig3}
\end{figure}

During this period, the profiles of the permitted Fe {\sc ii} emission lines also underwent significant changes, as seen in the bottom panel of Fig.\,\ref{fig1} and fragments of Fig.\,\ref{fig3}. For the
Fe\,{\sc ii} 6432 \AA\, line shown in Fig.\,\ref{fig3}, the intensity and half-width varied over time, while for the Fe\,{\sc ii} 6456 \AA\, line, which exhibits an inverse P~Cygni profile, the peak positions and the peak intensity ratio were changing.

\begin{figure}[hbtp]
\hbox{
\includegraphics[angle=0,width=0.35\textwidth,bb=0 0 655 710,clip]{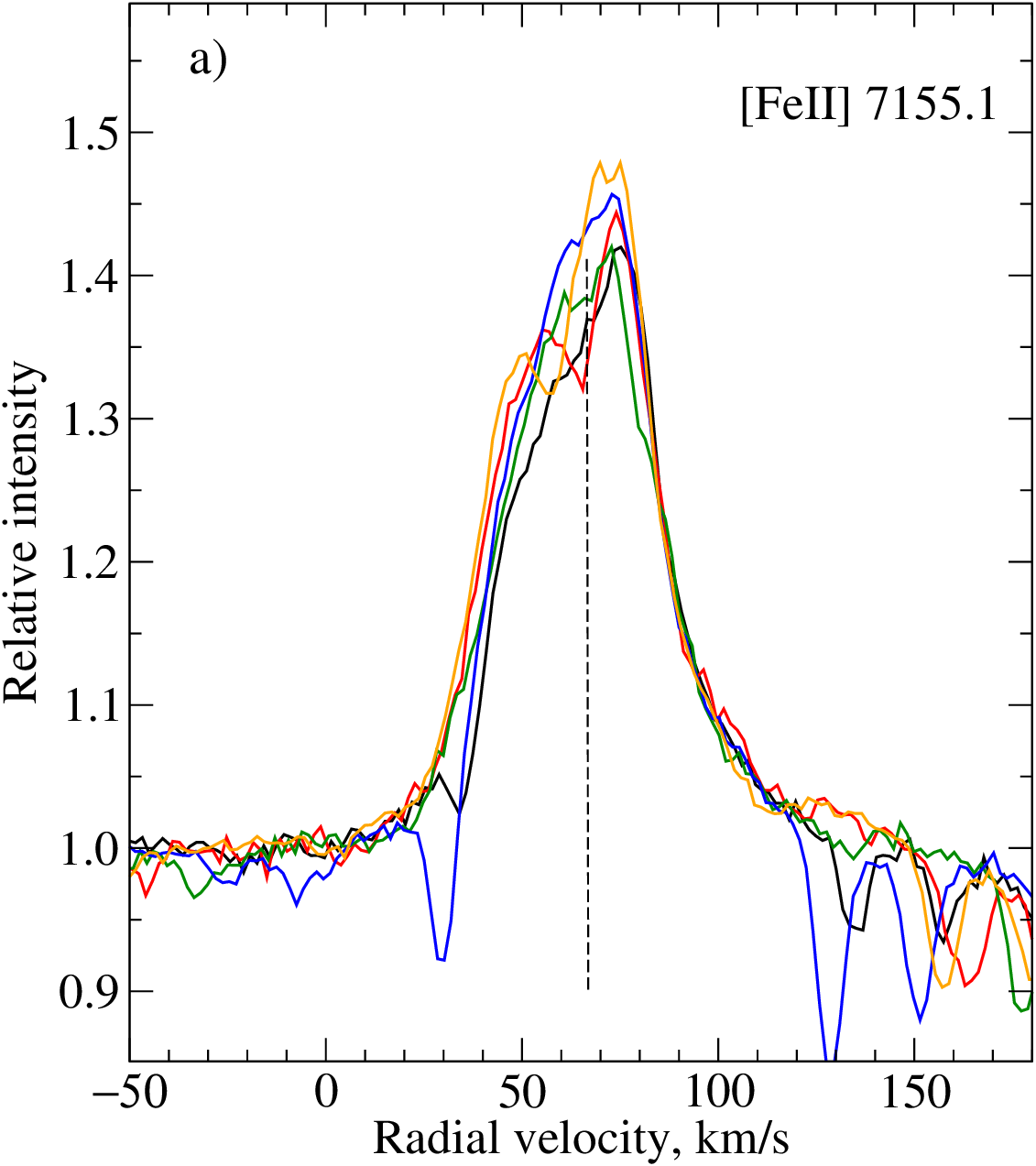}
\hspace{-1.0cm}
\includegraphics[angle=0,width=0.36\textwidth,bb=0 0 650 720,clip]{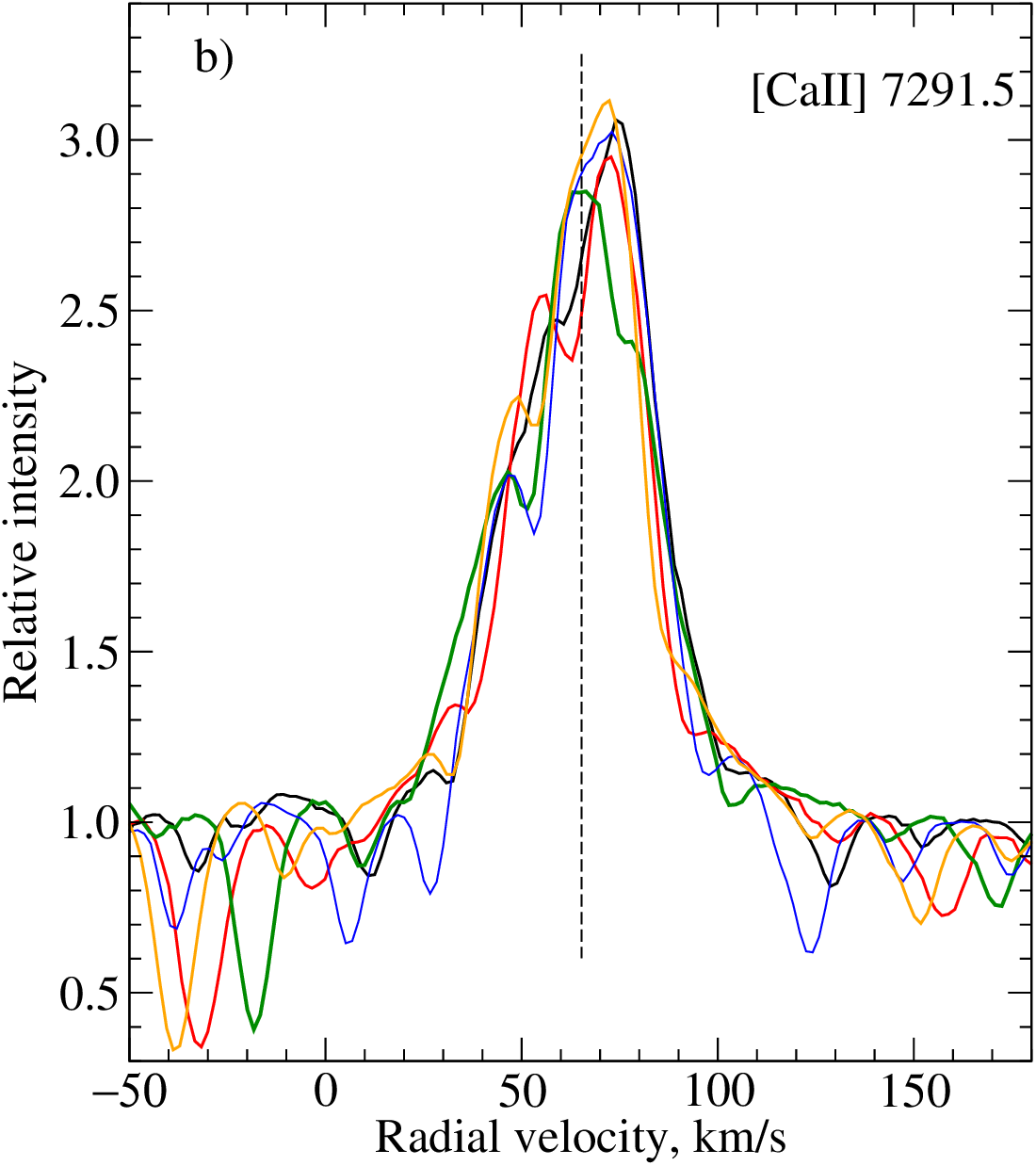}
\hspace{-1.0cm}
\includegraphics[angle=0,width=0.35\textwidth,bb=0 0 650 720,clip]{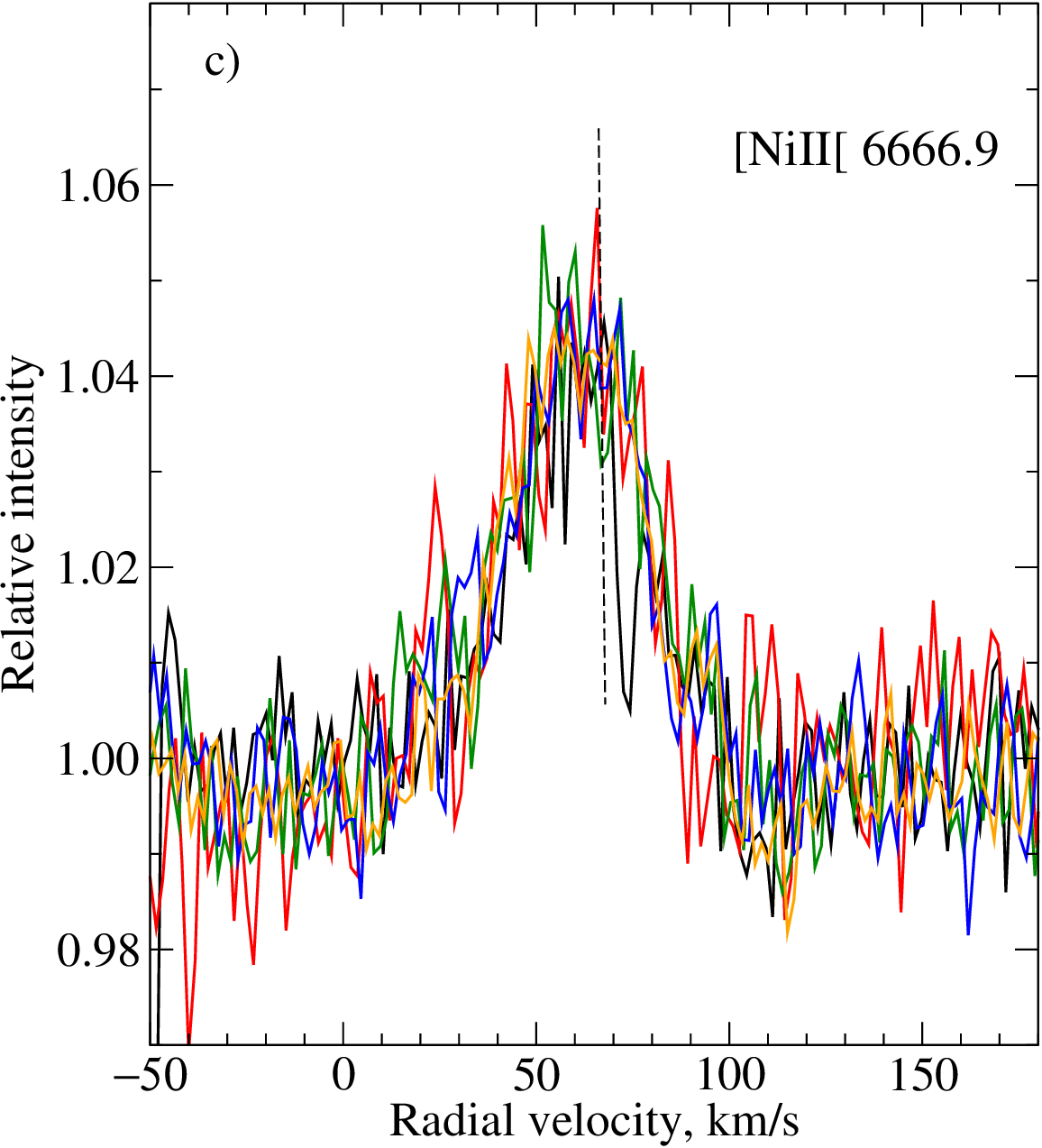}}
\caption{Profiles of selected forbidden lines taken on different years shown by the
following colors: 2018 -- dark green; 2020 - black; 17.06.2025 -- red; 01.10.2025 -- blue; and 02.07.2026 -- orange}
\label{fig4}
\end{figure}

In the 2018 spectrum, the profile of this feature completely changed to a double-peaked shape. The behavior of this line serves as a representative example of other features of this type. It effectively explains the significant discrepancy in the mean velocities listed in Table\,\ref{tab1}, specifically those derived from the absorption and emission components of the lines exhibiting inverse P Cygni profiles. In this spectrum, lines of this type displayed such diverse profile variations that, for certain features, it was impossible to measure the velocity of their long-wavelength components (which indicate material accretion) or determine the mean velocity V$_{\rm sys}$ (PCyg-abs).
This non-standard behavior of the long-wavelength components of the inverse P~Cygni-type profiles was previously noted in \citep{Hump2002}, who proposed explaining this behavior by variations in the kinematic state of their formation region.

In general, the profiles of the lines that form in the transition region between the pseudophotosphere and the envelope change continuously. In contrast, the profiles of the forbidden emission lines (both their positions and intensities) remain unchanged within the observational uncertainties. This is clearly demonstrated by the profiles of the [Fe\,{\sc ii}], [Ca\,{\sc ii}], and [Ni\,{\sc ii}] forbidden lines shown in Fig.\,\ref{fig4}. Comparison of the profiles in Figs.\,\ref{fig3} and \ref{fig4} reveals that the permitted emission lines are broader. Figure\,\ref{fig3}c displays the profile of the
N\,{\sc i}\,7468\,\AA\, line, one of the photospheric absorption lines in our sample that confirms the nitrogen enrichment in the star's atmosphere that occurred during its prior evolutionary history. Figure\,\ref{fig3}c shows changes in the position of the N\,{\sc i} 7468 \AA\, line absorption core in the velocity range between 60 and 75km\,s$^{-1}$ on different observation dates, accompanied by a noticeable change in absorption depth.

In column~7 of Table\,\ref{tab1}, we present the mean velocities of the diffuse interstellar bands (DIBs) identified in the spectra of V1302\,Aql. Within the measurement uncertainties, these results are consistent with the data reported in \citep{Klochkova2016}. A similar conclusion applies to the stability of the positions of the five components of the Na\,{\sc i} 5889 and 5895\,\AA\, doublet
D--line profiles, as well as of the three components of the K\,{\sc i}\,7665 \AA\, line, which were previously studied in \citep{Klochkova2016}.

\subsection{The Velocity Pattern}

The results of our study of the kinematic state of the V1302\,Aql system based on many years of high-resolution spectroscopy at the BTA telescope are summarized in Table\,\ref{tab1}. The first row lists the velocities measured from various types of spectral features in our first spectrum of V1302\,Aql obtained in 1997 \citep{atlas}.
The second row shows the mean velocity for the same types of lines detected in 2001--2014, while the third raw shows analogous results for six nights in 2018–-2026. The bottom row gives the mean velocity for the most recent years of observations (2025--2026).

Column 2 gives the mean velocity derived from the forbidden emissions, whose positions, as mentioned above, do not change with time. The mean velocity V(Emis-forb)\,= $65.0\pm0.3$ km\,s$^{-1}$ for the six dates in 2018–-2026 agrees with the mean velocity for this type of emission features obtained in 2001--2014, given in Table\,1 in \citep{Klochkova2016}, and adopted as the systemic velocity, V$_{\rm sys} = 65.0 \pm 0.3$ km\,s$^{-1}$. Column 3 contains the results for V(Pure-abs) obtained from photospheric-type metal absorptions (N\,{\sc i}, Si\,{\sc ii}, Ti\,{\sc ii}, Cr\,{\sc ii}, and
Fe\,{\sc ii}) that were measured with an uncertainty of $\sim$ 2 km\,s$^{-1}$ and vary with time.
For the six dates in 2018--2026, we derived a mean V(Pure-abs)\,=\,$75.0 \pm 0.4$ km\,s$^{-1}$ with a standard deviation of K\,=\,1.02 km\,s$^{-1}$.

We emphasize the closeness of the standard deviation of the velocity, K\,=\,1.27 km\,s$^{-1}$, derived from the photospheric-type absorptions shown in Table\,1  \citep{Klochkova2016} with the same NES spectrograph in 2001--2014.
However, it should be noted that the mean V(Pure-abs) in 2001--2014 coincides with the systemic velocity, while in the spectra taken in 2018--2025 it exceeds the systemic velocity by
11.3\,km\,s$^{-1}$.

In the absence of evidence for a companion \citep{Koumpia22}, variability in the positions of pure absorptions may indicate low-amplitude pulsations in the stellar atmosphere. The variability of K $\sim$ 1.2 km\,s$^{-1}$ remains stable for nearly 30 years, from 2001 to 2026.
It should also be noted that the stable position of the absorption core of the H$\alpha$ profile (see Fig.\,\ref{fig2}) is close to the mean value of V(Emis-forb), i.e., to the systemic velocity.

The numerous velocity measurements of features of different types carried out over the years
\citep{Oudm96, Hump2002, Klochkova2016}, seem to imply no fundamental changes in the kinematic state of the V1302\,Aql system over the last three decades. In particular, the mean velocities derived from features of different types in the spectra obtained in 2018--2025 are consistent with the long-term averaged velocity data for 2001--2014 based on the homogeneous collection of BTA spectra summarized in Table\,1 in  the paper \citep{Klochkova2016}.

However, we note a significant variability of V(Emis-perm) for individual permitted emissions formed in the envelope and observed in the spectra obtained on two nights in 2025.
Between these dates, an inversion of the P\,Cygni--type profile was also recorded, resulting in changes in the velocities measured from these features. The variability of the profiles of these features is illustrated in Fig.\,\ref{fig1} and, over a longer time interval, in Fig.\,\ref{fig4} using the example of two Fe\,{\sc ii} emissions at 6432 and 6456 \AA\, with excitation potentials of 2.89 and 3.90\,eV, respectively.
The specific behavior of the permitted emissions, combined with the distinct behavior of the H$\alpha$ profile in the same year (2025) manifests an instability in the complex envelope and suggests that further changes in the V1302\,Aql system can be expected.

Finally, let us return to V509\,Cas, a close relative of V1302\,Aql.
The spectral features identified in the spectrum of this bright and therefore well-studied Galactic YHG (e.g., a complex H$\alpha$ profile, permitted and forbidden metallic emissions) and their behavior over time largely coincide with the characteristics of the V1302\,Aql spectrum.
Authors \citep{Nieuwen2012} noted that V509\,Cas also passed through a long ''zigzag'' path on the HRD and approached the boundary of the Yellow Void.
Long-term monitoring of V509\,Cas at BTA in 1996–-2018 \citep{V509Cas} revealed the stability of its spectrum, the kinematic state of the atmosphere and the envelope as a whole.
At the same time, variability in the positions of the cores of strong absorptions of iron-group ions was found, leading to the conclusion that pulsations occur in the atmosphere. These pulsations are manifested, in particular, in variability in the position of the profile of the familiar N\,{\sc i} 7468 \AA\, absorption line.

Previously,  Sheffer and Lambert  \citep{Lambert} found a pulsation semi-amplitude of K\,=\,2.5 km\,s$^{-1}$ and probable pulsation periods, with a dominant period of $\sim$ 420 days.
Additionally, unlike in V1302\.Aql, high-excitation forbidden emissions [N\,{\sc ii}]\,5754, 6548,
and 6584 \AA\, with strictly stable positions, were identified in the spectrum of V509\,Cas, and numerous [Fe {\sc ii}] emissions, indicating a high temperature of its envelope.
Thus, individual differences can be identified even among closest relatives.

According to ASAS data, the optical brightness variability at the level of 0.2--0.5\,mag is characteristic of all members of the YHG family outside outbursts and, as noted in  \citep{Jager2001}, is a consequence of their internal dynamical instability, which causes mass loss and formation of a structured circumstellar gaseous-and-dusty environment.

Detailed studies with high-resolution spectroscopy make it possible to detect peculiarities of the spectrum and manifestations of spectral and velocity instability in the form of low-amplitude pulsations.
An example is HD\,179821, the optical counterpart of the IR  source IRAS\,19114+0002, which was considered a low-mass post-AGB star due to its infrared excess. Reddy and Hivnak~\cite{Reddy} expressed doubts about this status. Based on analysis of high-resolution spectra obtained with the 2.7\,m Harlan J. Smith telescope of the McDonald Observatory, they determined a luminosity close to the Humphreys–Davidson limit and found unusual chemical abundances.
Other spectral features, evidence of pulsations and turbulence in the atmosphere of HD\,179821 were found on the basis of a combined collection of spectra created by \c{S}ahin et al~\citep{Sahin} from long-term spectroscopic monitoring with the BTA and McDonald telescopes.
The high-luminosity of HD\,179821 was established in \citep{Sahin} on the basis of its atmospheric chemical composition characteristic of evolved massive stars.

\section{Conclusions}\label{conclus}

An important result of the study of the optical spectrum of V1302\,Aql in recent years is the conclusion that the behavior of the H$\alpha$ profile has changed significantly.
For the first time, following the stability (or only minor changes) in the intensity of the short-wavelength peak of the H$\alpha$ profile in 2001--2014, we recorded a significant decrease in the intensity of both peaks between 2018 and 2020, followed by their rapid increase over a 100--day interval in 2025.
Throughout the entire period of our observations, the intensity of the long-wavelength peak decreased by $\sim$30\% and reached its minimum.

In addition, the appearance of a fine structure at the top of the long-wavelength wing was recorded. This structure persisted in the spectra obtained in 2025--2026 during the rapid increase in the intensity of this peak.
Thus, we conclude that substantial changes in the intensity of the H$\alpha$ peaks were recorded while their positions remained constant.

The observation of recent changes in the double-peaked H$\alpha$ profile allows us to suggest that changes in the line intensity became more frequent, as have variations in the widths of both peaks.
This phenomenon may be a consequence of changes in the physical conditions of the citcumstellar disk with an inhomogeneous density distribution. In particular, influence of variable accretion is possible.

The kinematic state of the V1302\,Aql system has changed significantly compared to the spectroscopic results obtained in 2001--2014.
Based on the photospheric-type absorptions, velocity variations with a standard deviation of K $\sim 1.0$~km\,s$^{-1}$ from the mean value was found. This is consistent with the estimate of this parameter from observations in 2001--2014 and may imply the constant presence of low-amplitude pulsations in the pseudo-photosphere over a quarter of a century.
However, the mean velocity V$_{\rm mean} = 63.7\pm0.3$~km\,s$^{-1}$ measured in 2001--2014 is lower by 11.3~km\,s$^{-1}$ and closer to the systemic velocity than to that measured in 2018–-2026.

The substantial difference in the velocity derived from the individual permitted emissions, V(Emis-perm), for two dates in 2025, combined with the distinct behavior of the H$\alpha$ profile in the same year, may indicate a disruption of the stability of the complex envelope and suggest that substantial changes in the state of the V1302\,Aql system may be expected.
We are convinced that frequent spectroscopic monitoring of the yellow hypergiant V1302\,Aql is necessary.

\section*{Acknowledgments}
The work was supported by the state assignment of the Special Astrophysical Observatory of
the Russian Academy of Sciences approved by the Ministry of Science and Higher Education of
the Russian Federation.

This research was completed by the state request to the Special Astrophysical Observatory of the Russian Academy of Sciences approved by the Ministry of science and Higher Education of the Russian Federation.
The project was partly carried out within the framework of  Project No.\,BR24992759 ''Development of the concept for the first Kazakhstani orbital cislunar telescope---Phase I'', financed by the Ministry of Science and Higher Education of the Republic of~Kazakhstan).

\end{document}